\documentclass[conference]{IEEEtran}
\pdfoutput=1 
\IEEEoverridecommandlockouts

\usepackage{cite}
\usepackage{amsmath,amssymb,amsfonts}
\usepackage{algorithmic}
\usepackage{graphicx}
\usepackage{textcomp}
\usepackage{xcolor}
\usepackage{hyperref}  
\usepackage{array} 
\usepackage{titlesec}
\usepackage{afterpage}
\usepackage{float}
\usepackage{lineno}
\usepackage{array} 
\usepackage{adjustbox}
\usepackage{tabularx}
\usepackage{multirow} 
\usepackage{bigstrut} 
\usepackage{booktabs}
\usepackage{makecell}
\usepackage{graphicx}
\usepackage{subfigure}
\usepackage{subcaption}
\usepackage[table]{xcolor}

\def\BibTeX{{\rm B\kern-.05em{\sc i\kern-.025em b}\kern-.08em
    T\kern-.1667em\lower.7ex\hbox{E}\kern-.125emX}}
\begin{document}

\title{Learning Analytics and Student Success: A Framework for Identifying Engagement Profiles }

\author{\IEEEauthorblockN{William Franz Lamberti\IEEEauthorrefmark{1},
{Akanksha Sharma}\IEEEauthorrefmark{2}, John Schell \IEEEauthorrefmark{3},
Sharmin Abdullah\IEEEauthorrefmark{4}}
\IEEEauthorblockA{\textit{Computational and Data Sciences}\\
\textit{College of Science}\\
\textit{George Mason University }\\
Fairfax, VA, United States \\
Email: \IEEEauthorrefmark{1}wlamber2@gmu.edu,
\IEEEauthorrefmark{2}asharm45@gmu.edu,
\IEEEauthorrefmark{3}dschell@gmu.edu,
\IEEEauthorrefmark{4}sabdul9@gmu.edu}}

\maketitle
\IEEEpubidadjcol

\begin{abstract}
 Understanding student engagement in higher education requires more than tracking clicks or logins. This study presents a learning analytics framework that uses unsupervised machine learning to identify distinct student engagement profiles from Canvas Learning Management System (LMS) behavioral data. Using 
Principal Component Analysis (PCA) on data from approximately 100 students across three sections of a 100-level computing course at George Mason University, offered in both in-person and synchronous online modalities, we identify three interpretable dimensions of engagement: academic performance, behavioral consistency, and browsing efficiency. A two-component PCA solution explains approximately 80\% of behavioral variation; a three-component solution captures roughly 90\%, revealing eight distinct student personas ranging from the Ideal Student to Passively Engaged and Quietly Disengaged profiles. Critically, academic performance and behavioral consistency emerge as largely independent dimensions, and engagement profiles are not differentiated by course delivery format. These findings challenge the assumption that higher LMS activity indicates stronger engagement, and demonstrate that no single behavioral metric adequately captures student engagement. This framework equips educators and higher education administrators with an interpretable, data-driven tool to identify at-risk students early, understand the multidimensional nature of engagement, and design targeted interventions that reflect the contextual realities of student learning.
\end{abstract}

\begin{IEEEkeywords}
learning analytics, student engagement, Canvas LMS, principal component analysis, 
unsupervised machine learning, student success
\end{IEEEkeywords}

\section{Introduction}
Learning Management Systems (LMSs) such as Canvas have become central components of higher education, providing instructors and institutions with unprecedented access to student activity data \cite{Turnbull2019, Wicaksono_2021}. Every interaction within an LMS, from logins and assignment submissions to discussion participation and content access, creates a digital record that can be analyzed to better understand student learning behaviors. In this context, Learning Analytics (LA) has emerged as a rapidly growing field focused on transforming educational data into actionable insights that support teaching, learning, and student success \cite{Ferguson2012}.

Student engagement is widely recognized as one of the strongest indicators of academic achievement \cite{Kahu02012018}. Theoretically, engagement is  defined as a multidimensional construct spanning behavioral, emotional, and cognitive dimensions \cite{fredricks_school_2004, Kahu02012018}. However, empirical research has not kept up with this theoretical framing. A systematic evidence map 243 studies found that most research on student engagement focuses narrowly on behavioral indicators such as clicks, logins, and time-on-task, while emotional and cognitive dimensions are barely measured\cite{bond_mapping_2020}. This gap widened further as institutions adopted LMS platforms, which generated abundant behavioral data but provide little insights into deeper dimensions engagement \cite{bergdahl_unpacking_2024}. A review of over 200 studies confirmed that 95\% of studies tracked engagement exclusively using visible behavioral attributes, with emotional and cognitive dimensions rarely measured and also identified a weak methodological reporting throughout the literature, as many studies failed to specify which dimension of engagement was under study, limiting cross-study comparability\cite{bergdahl_unpacking_2024}.

To extract richer insights from LMS data, researchers have increasingly turned to machine learning (ML) \cite{https://doi.org/10.1002/widm.1355}. Early work demonstrated that ML model trained on behavioral features such as discussion posts and quiz attempts could predict student engagement levels with reasonable accuracy. Building on these studies, a more recent work applied Decision Trees, Random Forests, Support Vector Machines and Multi-Layer Perceptrons to LMS data from Gulf Cooperation Council universities achieving a peak engagement classification of 92.3\%\cite{alnoori_employing_2025}. However, this level of performance reflects a methodological limitation common to supervised approaches: the engagement labels used to train these models were themselves derived from the same behavioral data being modeled. As a result, such models primary reproduce the researchers' own predefined definition of engagement rather than revealing genuinely new patterns in student behavior. This suggests that supervised methods of this kind, however accurate, may still be constrained by the assumptions embedded in their training labels.

Subsequent research has refined the supervised paradigm without resolving underlying constraint.  A review of 75 studies found that engagement prediction and performance forecasting were among the most common applications of ML in this space, particularly using Random Forest and neural network architectures\cite{rodriguez-ortiz_machine_2025} . Other work explored how engagement evolved over time rather than relying on a single semester-level metric: grouping structurally similar courses prior to training improved predictive generalizability  \cite{poellhuber_cluster-based_2023}, and models that tracked behavior on a weekly basis outperformed those relying on aggregated predictive accuracy\cite{chen_utilizing_2020}. While these advances improved prediction accuracy, they introduced a new challenge: as the resulting models functioned as "black boxes," providing risk scores without explanation of the underlying reasoning.

To address this gap, we present a student engagement analysis using data collected from Canvas LMS across multiple sections of Computing for Scientists, CDS 130, at George Mason University (GMU). Rather than relying on predefined engagement labels or performance-based outcomes, the proposed framework applied unsupervised machine learning techniques to the full set of Canvas LMS behavioral data to discover latent engagement patterns directly from student activity.  More broadly, this project serves as a foundational work for the institutional adoption of engagement analytics and contributes to the growing body of research on data-informed teaching and learning in higher education.

\section{Methods}
This study uses LMS activity data collected from Canvas across 3 sections of a 100-level computing course, offered in-person and synchronous online modalities during the same semester. We discuss the data collection and preparation, and the methods we utilized for analyzing the data.

\subsection{Data collection and preparation}

The combined dataset contains records for approximately 100 students across 220 assignments. Once all activity, submission, and login events are merged, the dataset yields over 22,000 student-assignment interaction records. After feature engineering, each student is represented by 7 engagement related variables, including login frequency, login time variability, submission timelines, average score, and temporal access patterns.  This results in a high-dimensional feature space relative to the number of students, with several variables showing natural correlation.  For example, total logins and login variance both reflect Canvas access behavior. 

The data was collected by making multiple API calls to the Canvas LMS. The results of the calls were then collated into an excel sheet. The excel sheet is the collected dataset.  The collected dataset contains information at multiple levels of granularity, including student-level, assignment-level, and student-assignment-level data. The dataset was structured into relational model, allowing efficient connections across these levels and consistent tracking of student activity.  Some variables initially contained identifying information, such as discussion posts. All data were fully anonymized to comply with FERPA regulations. 

The raw dataset could not be used directly due to inconsistencies, including discussions posts having identifiable details, stale links, irrelevant variables and missing values. Therefore, the following preprocessing steps were applied:

\begin{itemize}
  \item Removal of variables unrelated to engagement analysis.
  \item Handling of missing values, either by row-wise removal or by mean imputation, to minimize data shrinkage.
  \item Imputation of missing date values using the start or end date of the semester to maintain temporal consistency.
    \item Standardization(zero mean, unit variance) of numerical features since the measures have different units without standardization.
\end{itemize}

Seven engagement-related features were engineered from the raw LMS logs, including login frequency, login time variability, time-of-day access patterns, assignment submission timelines, and behavioral changes around the Fall Break period. See Table~\ref{tab:appendix_results} for the complete overview. 

\begin{table}[!t]
\caption{Engineered Feature Descriptions}
\label{tab:appendix_results}
\centering
\footnotesize
\renewcommand{\arraystretch}{1.2}
\begin{tabular}{|p{2.2cm}|p{2.2cm}|p{3.2cm}|}
\hline
\textbf{Variable} & \textbf{Feature} & \textbf{Description} \\
\hline
access\_monthyear & Access Month/Year & Month and year extracted from the \texttt{access\_at} timestamp. \\
\hline
access\_time & Access Time & Time of day the student accessed the LMS (24-hour format). \\
\hline
fall\_break\_bucket & Fall Break Period & Indicates whether access occurred before or after Fall Break. \\
\hline
missing\_or\_late & Missing/Late Assignments & Total number of late or missing assignments for each student. \\
\hline
submission\_score & Average Submission Score & Average assignment score, including late or missing submissions. \\
\hline
login\_variance & Login Time Variability & Variability in login times throughout the day. \\
\hline
total\_logins & Total Logins & Total number of LMS login events for each student. \\
\hline
\end{tabular}
\end{table}

\subsection{Dimensionality reduction using PCA}

Principal component analysis (PCA) is applied to find a low-dimensional representation of the student engagement data that retains as much of the original variation as possible. Summarizing the descriptions from others nearly word for word\cite{lattin_analyzing_2003, izenman_modern_2008, lamberti_william_franz_overview_2022}, PCA performs \begin{equation}
    \epsilon_j = \sum_{i=1}^r b_{ji}X_i, \forall j\in\{1,...,t\},
\end{equation}

\noindent such that $X_i$ is the $i^{\text{th}}$ vector where $i \in \{1,..., r\}$, $t\leq r$, $\epsilon_j$ is the $j^{\text{th}}$ principal component or score, and $b_j$ is the $j^{\text{th}}$ the eigenvector \cite{hotelling_analysis_1933}.  The loading vectors are ranked by their eigenvalues, and only the top $k$ are retained, where $k < p$. The original data is then projected onto these $k$ directions, producing a smaller set of uncorrelated variables  called principal components scores, that captures most of the variation in student engagement behavior while removing redundant dimensions.  For example, the first two principal component accounts for $\frac{\lambda_1+\lambda_2}{\sum_{j=1}^r \lambda_j } \times 100 \%$ of the variation in the data \cite{hotelling_analysis_1933}. 

Before clustering, all standardized engagement features were run through PCA. The number of components kept was decided using the Kaiser criterion, which keeps any component with an eigenvalue greater than or equal to 1 \cite{kaiser_application_1960}. This was assessed using a scree plot of Fig.~\ref{fig:feature_distribution} of eigenvalues by component. This criterion supported using two principal components as the primary basis for clustering.   

However, strictly following the Kaiser criterion is not required, as there are many suitable guidelines for selecting the number of components \cite{lamberti_william_franz_overview_2022}.  Thus, a three component solution was also constructed.  When adding a third component, the amount of variation explained goes from about 80\% to 90\%.  This large gain was worth investigating despite increasing the complexity of the final solution.

\section{Results}

We first provide our exploratory engagement dashboard.  This informed subsequent feature engineering decisions which were used in PCA.  

\subsection{Engagement dashboard}
\begin{figure*}[!htbp]
\centering
\includegraphics[width=\textwidth]{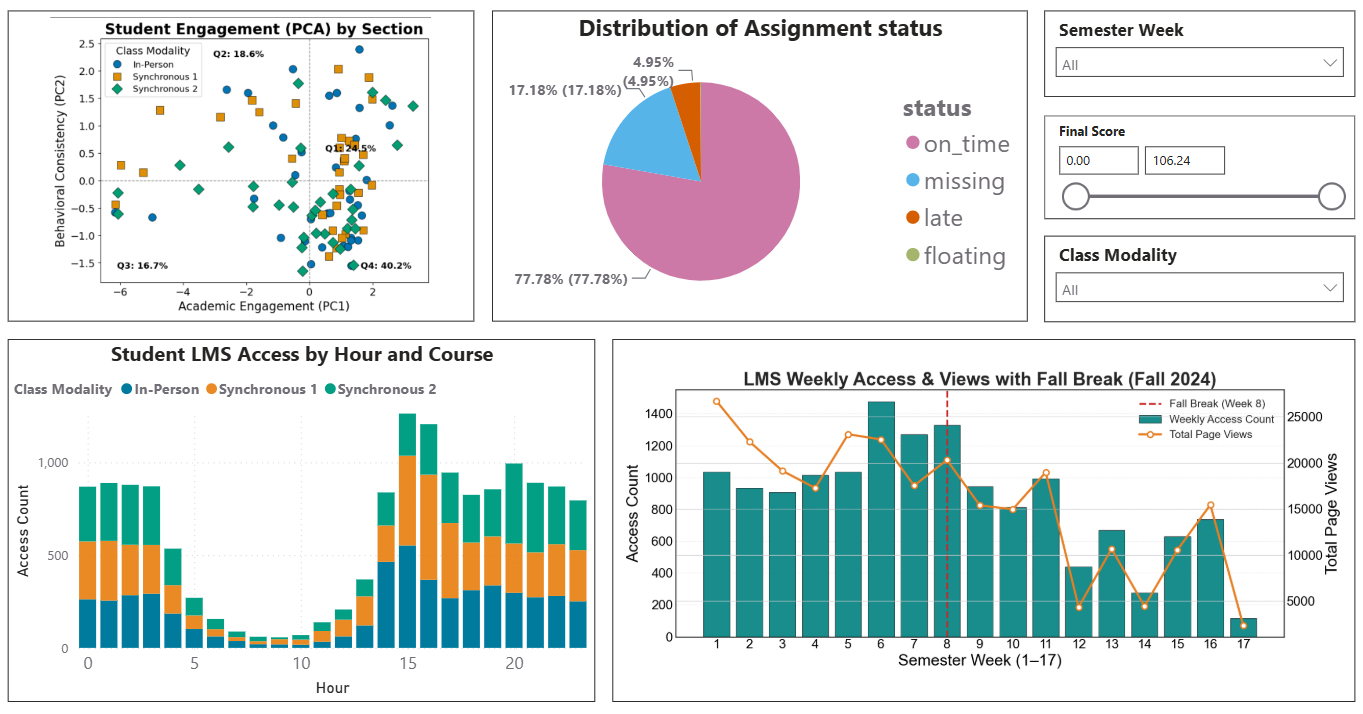}
\caption{Engagement dashboard summarizing Canvas LMS activity across all three course sections.}
\label{fig:dashboard}
\end{figure*}

To make the underlying behavioral data accessible to admins without requiring direct interpretation of PCA or K-Means output, an interactive dashboard was developed to summarize engagement activity across the three course sections. The dashboard presents a series of visual summaries drawn from raw Canvas LMS activity, allowing engagement patterns to be reviewed at a glance. These summaries include a breakdown of assignment status across the term (eg., on-time, later, or missing submissions), a view of how access to course material varies by time of day and by course section, and a weekly view of overall LMS access and content views across the Fall 2024 semester, with the Fall Break period highlighted to help distinguish typical engagement patterns from disruptions around the break. A screenshot of the dashboard is shown in Figure \ref{fig:dashboard}.

\subsection{Dimensions of engagement}
PCA identified two principal components that met the Kaiser criterion: $PC1$, which reflects academic performance and engagement, and $PC2$, which reflects behavioral consistency.  A three-component solution incorporating $PC3$ was additionally constructed. $PC3$ reflects depth of engagement.  Table \ref{tab:pca} summarizes how high and low scores on each component map onto observed student behavior.

\begin{table}[!http]
\caption{PCA Component Interpretation}
\label{tab:pca}
\centering
\footnotesize
\renewcommand{\arraystretch}{1.2}

\begin{tabularx}{\columnwidth}{|>{\raggedright\arraybackslash}p{2.2cm}|X|X|}
\hline
\textbf{Component} &
\textbf{High Score Indicates} &
\textbf{Low Score Indicates} \\ \hline

PC1 -- Academic Performance/Engagement &
On-time submissions, strong scores, active participation &
Missing assignments, poor performance, minimal participation \\ \hline

PC2 -- Behavioral Consistency &
Irregular login patterns, heavy browsing behavior &
Consistent routines, participation-focused or minimal check-ins \\ \hline

PC3 -- Browsing efficiency &
Heavy page viewing, frequent logins &
Irregular login times with less browsing and higher scores
\\ \hline

\end{tabularx}
\end{table}

\subsection{PCA visualization and student profiles}
\begin{figure}[!htbp]
\centering
\includegraphics[width=\columnwidth]{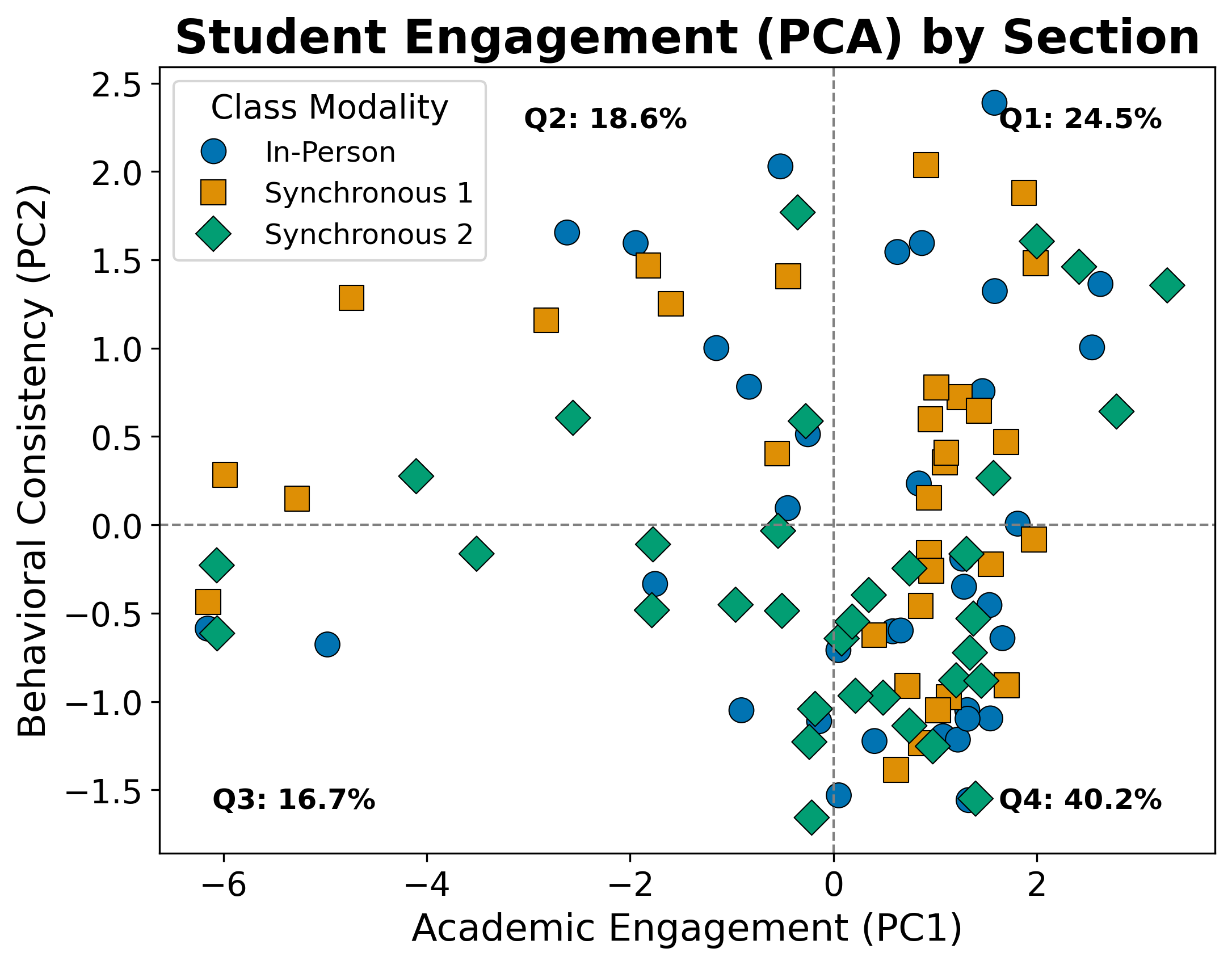}
\caption{Student distribution across PC1 (academic performance/engagement) and PC2 (behavioral consistency), colored by course modality.}
\label{fig:pca_clusters}
\end{figure}

\begin{figure*}[!htbp]
    \centering
    \begin{minipage}[b]{0.32\linewidth}
        \centering
        \includegraphics[width=\linewidth]{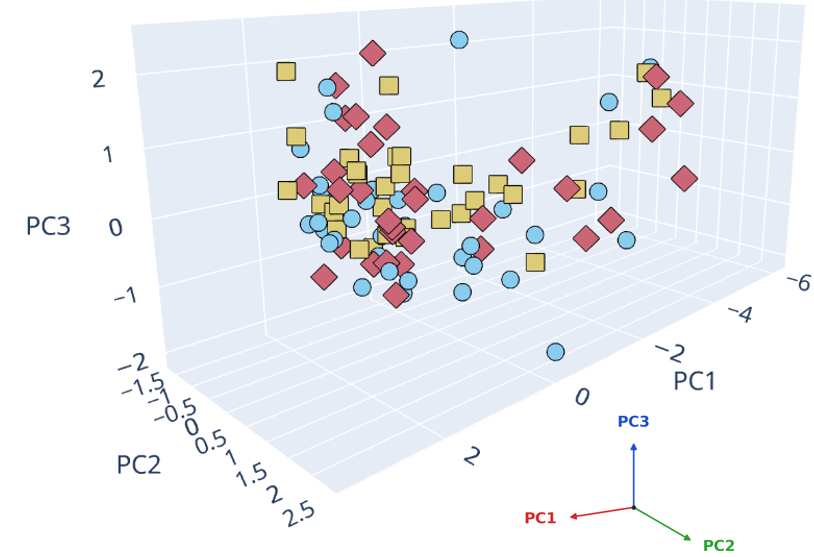}
        \\[4pt]\small (a) Front view
    \end{minipage}
    \hfill
    \begin{minipage}[b]{0.32\linewidth}
        \centering
        \includegraphics[width=\linewidth]{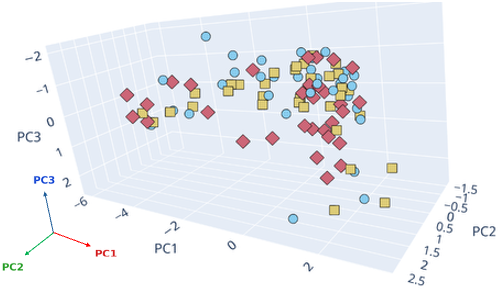}
        \\[4pt]\small (b) Side view
    \end{minipage}
    \hfill
    \begin{minipage}[b]{0.32\linewidth}
        \centering
        \includegraphics[width=\linewidth]{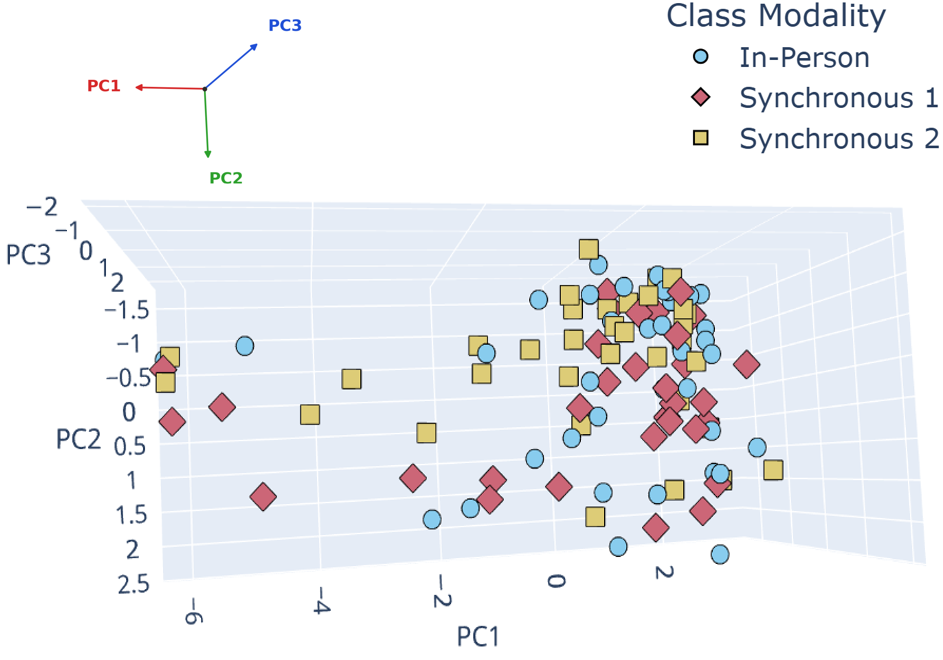}
        \\[4pt]\small (c) Top view
    \end{minipage}
    \caption{Front, side, and top views of the three-dimensional PCA visualization of student engagement patterns where PC1 = Academic engagement, PC2 = Behavioral consistency, PC3 = Browsing efficiency}
    \label{fig:pca_3d}
\end{figure*}

Figure \ref{fig:pca_clusters} visualize how students distribute across the two primary dimensions, every student was plotted on a two-dimensional plane using $PC1$ (academic performance / engagement) on the x-axis and $PC2$ (behavioral consistency) on the y-axis.  Figure \ref{fig:pca_3d} extends this to the third PC. Each point represents a single student and is color-coded by course modality (in-person, online synchronous Section 1, or online synchronous Section 2). Figure \ref{fig:pca_clusters} is divided into four quadrants based on whether each student's $PC1$ and $PC2$ scores falls above or below zero, producing engagement profiles.  Table \ref{tab:pc_interpretation} summarizes the resulting 3 PCA solution profiles and their proportion share of the sample.

\begin{table*}[!htbp]
\caption{Student persona summary. Shaded rows indicate students performing well, representing 64.7\% of the data. Percentages do not add to 100\% due to rounding.}
\label{tab:pc_interpretation}
\centering
\footnotesize
\renewcommand{\arraystretch}{1.2}
\begin{tabular}{|c|c|c|p{6.5cm}|c|}
\hline
\textbf{PC1} & \textbf{PC2} & \textbf{PC3} & \textbf{Student Persona} & \textbf{\% of data} \\ \hline

\rowcolor{gray!20}
High & Low  & Low  & Ideal Student: High performing, consistent, and actively engaged.                                          & 24.5\% \\ \hline
\rowcolor{gray!20}
High & Low  & High & Great Forgetful Student: High performing and actively engaged, but a large number of page views.          & 15.7\% \\ \hline
\rowcolor{gray!20}
High & High & High & Active but Scattered: Doing well academically, but participation or engagement is irregular.               & 13.7\% \\ \hline
Low  & High & Low  & At-risk and Irregular: Struggling academically with divergent behaviors.                                   & 13.7\% \\ \hline
\rowcolor{gray!20}
High & High & Low  & Great Scattered Student: High performing and actively engaged, but somewhat scattered.                     & 10.8\% \\ \hline
Low  & Low  & High & Passively Engaged: Low academic performance despite being ``technically'' present.                         & 8.8\%  \\ \hline
Low  & Low  & Low  & Quietly Disengaged: Low academic performance and low classroom engagement.                                 & 7.8\%  \\ \hline
Low  & High & High & At-risk and Scattered: Struggling academically with large variance in engagement.                          & 4.9\%  \\ \hline

\end{tabular}
\end{table*}

\section{Discussion} 

\subsection{Independence of academic performance and behavioral consistency}

The quadrants proportion in Figure \ref{fig:pca_clusters} suggests that academic performance/engagement (PC1) and behavioral consistency (PC2) are relatively independent dimensions of student behaviors in this dataset. A student can be academically successful (high PC1) while exhibiting either routine-driven habits (low PC2) or more irregular , browsing-heavy patterns (high PC2).  The three-component solution extends this framework by incorporating PC3, which captures browsing efficiency. Within each of the four quadrants defined, students are further differentiated by whether their Canvas access is characterized by heavy passive browsing (High PC3) or more targeted, efficient access (Low PC3). This produces eight distinct student profiles summarized in Table~\ref{tab:pc_interpretation}.

\textbf{Ideal Student} (PC1 High, PC2 Low, PC3 Low, 24.5\% of students). These students represent the most complete convergence of favorable engagement signals: strong academic outcomes, consistent and predictable login routines, and targeted rather than browsing-heavy Canvas access. Their use of the LMS is purposeful and efficient, and their academic performance reflects it. This is the single largest profile in the dataset.

\textbf{Great Forgetful Student} (PC1 High, PC2 Low, PC3 High, 15.7\% of students). These students share the consistent routines and strong academic outcomes of the Ideal Student profile but accumulate a substantially higher volume of page views. Their heavy browsing may reflect thorough content review habits, repeated checking of course materials, or a tendency to navigate broadly before settling on a task. Despite the excess in page viewing, academic outcomes remain strong.

\textbf{Active but Scattered} (PC1 High, PC2 High, PC3 High, 13.7\% of students). These students achieve strong academic outcomes while combining irregular login timing with extensive page viewing. Both behavioral dimensions point toward high-volume, unpredictable Canvas engagement, yet this does not impede academic performance. This profile may reflect students who check in frequently throughout the day in an unstructured manner but nonetheless complete their work effectively.

\textbf{At-risk and Irregular} (PC1 Low, PC2 High, PC3 Low, 13.7\% of students). These students struggle academically and display irregular login patterns without compensating through heavy content review. Their Canvas engagement is both unpredictable in timing and limited in volume, suggesting that when they do access the course, it is not sustained or purposeful. This profile may include students who are gradually withdrawing from the course or who lack a coherent study strategy.

\textbf{Great Scattered Student} (PC1 High, PC2 High, PC3 Low, 10.8\% of students). These students perform well academically and display irregular login patterns, but their Canvas access is relatively targeted rather than browsing-heavy. The irregularity in timing does not appear to interfere with their ability to locate and engage with relevant content. This profile may characterize students with flexible schedules who access the course on their own terms while remaining academically on track.

\textbf{Passively Engaged} (PC1 Low, PC2 Low, PC3 High, 8.8\% of students). These students log in consistently and view a high volume of course pages yet produce poor academic outcomes. The regularity of their access distinguishes them from at-risk profiles driven by disorganization; they are, in a meaningful sense, technically present. However, their engagement appears to be passive rather than active, characterized by content viewing without productive follow-through on assignments or assessments.

\textbf{Quietly Disengaged} (PC1 Low, PC2 Low, PC3 Low, 7.8\% of students). These students show minimal Canvas activity across all three dimensions: weak academic performance, consistent but infrequent login behavior, and very limited page viewing. Their profile suggests a student who has effectively withdrawn from the course while maintaining occasional, routine check-ins. This may reflect students who disengaged early in the semester or who rely primarily on resources outside of Canvas.

\textbf{At-risk and Scattered} (PC1 Low, PC2 High, PC3 High, 4.9\% of students). These students represent the most disorganized engagement pattern in the dataset: poor academic outcomes combined with irregular login timing and heavy, unfocused browsing. The high page view volume suggests these students are accessing content, but the lack of academic follow-through indicates that this activity does not translate into learning. This is the smallest profile in the dataset but may warrant targeted intervention given the combination of high effort and low return.

\subsection{Instructional modality and individual variation}

No clear modality-specific separation was observed in the engagement profiles. Student from all three modalities are distributed across all four quadrants without forming modality-specific clusters.  A substantial share of the sample combines strong academic performance with consistent engagement, regardless of the course format. This pattern indicated that the engagement profile is better explained by individual behavioral differences than by instructional modality.  In summary, all three modalities are represented across all four profiles suggests that engagement profile is driven primarily by individual student behavior rather than course delivery format. 

\subsection{Future work}

Since this analysis only used 3 sections of CDS 130, more sections could be added.  Furthermore, other types of classes, such as Math or History classes, could be investigated.  Other classes from different subjects could reveal unique nuances. In other words, the engagement profiles reflect patterns within the available LMS features and require further validation before being generalized to broader learning contexts.

\section{Conclusion}

We show that student engagement is an intricate combination of different components of student behavior.  Single metrics like page views are not primary drivers of student engagement, but rather, a unique combination with multiple metrics.  This is critical for educators and higher education administrators to understand as a single interpretable metric does not adequately capture a highly engaged student. Furthermore, engaged students have a variety of manifestations depending on various factors. In contrast to more behavioral approaches, which may reduce engagement to a series of features moving up or down, our study helps to indicate that there are multiple habits associated with success or failure even within a small population of students. Knowledge of these habits could help faculty and administrators deliver interventions better aligned with the contextual nature of learning where students circumstances impact their learning experiences.

\section{Acknowledgments}

The following tools were used to write this manuscript: Overleaf, Writefull (which is built into Overleaf as of 2024), Microsoft Word, Notability on an iPad, 1st generation Apple Pencil, Macbook Pro personal and work computers, Ubuntu desktop homebuilt desktop computer, Patriot AI, Zotero, Power BI, Preview on Mac, Safari, and Firefox.  Tools not mentioned were unintentionally omitted.  

We would like to thank GMU Online and the Provost Office for funding this research.

\section{Author Contributions}

Dr. William Franz Lamberti is the PI and corresponding author of this study. He lead the research, directed the project, provided feedback on modeling components and visualizations, edited and wrote the paper, and funding efforts. 

Akanksha Sharma contributed by conducting the data engineering and analysis for the study, including the PCA and K-Means clustering. She also developed the interactive Student Engagement Analytics (SEA) dashboard, conducted the literature reviews, and wrote the majority of the initial version of the paper.

John Schell contributed by providing the original data and advising the team on the use of that data. He created the data pipeline and conducted the extraction, transformation, and loading of the data for analysis.

Dr. Sharmin Abdullah contributed by guiding the literature review and conceptual development of the study, and contributing to the writing, review, and editing of the manuscript and related funding proposals.

\bibliographystyle{IEEEtran}
\bibliography{main}

\begin{thebibliography}{10}
\providecommand{\url}[1]{#1}
\csname url@samestyle\endcsname
\providecommand{\newblock}{\relax}
\providecommand{\bibinfo}[2]{#2}
\providecommand{\BIBentrySTDinterwordspacing}{\spaceskip=0pt\relax}
\providecommand{\BIBentryALTinterwordstretchfactor}{4}
\providecommand{\BIBentryALTinterwordspacing}{\spaceskip=\fontdimen2\font plus
\BIBentryALTinterwordstretchfactor\fontdimen3\font minus
  \fontdimen4\font\relax}
\providecommand{\BIBforeignlanguage}[2]{{%
\expandafter\ifx\csname l@#1\endcsname\relax
\typeout{** WARNING: IEEEtran.bst: No hyphenation pattern has been}%
\typeout{** loaded for the language `#1'. Using the pattern for}%
\typeout{** the default language instead.}%
\else
\language=\csname l@#1\endcsname
\fi
#2}}
\providecommand{\BIBdecl}{\relax}
\BIBdecl

\bibitem{Turnbull2019}
\BIBentryALTinterwordspacing
D.~Turnbull, R.~Chugh, and J.~Luck, \emph{Learning Management Systems: An
  Overview}.\hskip 1em plus 0.5em minus 0.4em\relax Cham: Springer
  International Publishing, 2019, pp. 1--7. [Online]. Available:
  \url{https://doi.org/10.1007/978-3-319-60013-0_248-1}
\BIBentrySTDinterwordspacing

\bibitem{Wicaksono_2021}
\BIBentryALTinterwordspacing
G.~W. Wicaksono, P.~B. Nawisworo, E.~D. Wahyuni, and Y.~M. Cholily, ``Canvas
  learning management system feature analysis using feature-oriented domain
  analysis (foda),'' \emph{IOP Conference Series: Materials Science and
  Engineering}, vol. 1077, no.~1, p. 012041, feb 2021. [Online]. Available:
  \url{https://doi.org/10.1088/1757-899X/1077/1/012041}
\BIBentrySTDinterwordspacing

\bibitem{Ferguson2012}
R.~Ferguson, ``Learning analytics: Drivers, developments and challenges,''
  \emph{International Journal of Technology Enhanced Learning}, vol.~4, pp.
  304--317, 01 2012.

\bibitem{Kahu02012018}
\BIBentryALTinterwordspacing
E.~R. Kahu and K.~Nelson, ``Student engagement in the educational interface:
  understanding the mechanisms of student success,'' \emph{Higher Education
  Research \& Development}, vol.~37, no.~1, pp. 58--71, 2018. [Online].
  Available: \url{https://doi.org/10.1080/07294360.2017.1344197}
\BIBentrySTDinterwordspacing

\bibitem{fredricks_school_2004}
\BIBentryALTinterwordspacing
J.~A. Fredricks, P.~C. Blumenfeld, and A.~H. Paris, ``School {Engagement}:
  {Potential} of the {Concept}, {State} of the {Evidence},'' \emph{Review of
  Educational Research}, vol.~74, no.~1, pp. 59--109, 2004, \_eprint:
  https://doi.org/10.3102/00346543074001059. [Online]. Available:
  \url{https://doi.org/10.3102/00346543074001059}
\BIBentrySTDinterwordspacing

\bibitem{bond_mapping_2020}
\BIBentryALTinterwordspacing
M.~Bond, K.~Buntins, S.~Bedenlier, O.~Zawacki-Richter, and M.~Kerres, ``Mapping
  research in student engagement and educational technology in higher
  education: a systematic evidence map,'' \emph{International Journal of
  Educational Technology in Higher Education}, vol.~17, no.~1, p.~2, Jan. 2020.
  [Online]. Available: \url{https://doi.org/10.1186/s41239-019-0176-8}
\BIBentrySTDinterwordspacing

\bibitem{bergdahl_unpacking_2024}
\BIBentryALTinterwordspacing
N.~Bergdahl, M.~Bond, J.~Sjöberg, M.~Dougherty, and E.~Oxley, ``Unpacking
  student engagement in higher education learning analytics: a systematic
  review,'' \emph{International Journal of Educational Technology in Higher
  Education}, vol.~21, no.~1, p.~63, Dec. 2024. [Online]. Available:
  \url{https://doi.org/10.1186/s41239-024-00493-y}
\BIBentrySTDinterwordspacing

\bibitem{https://doi.org/10.1002/widm.1355}
\BIBentryALTinterwordspacing
C.~Romero and S.~Ventura, ``Educational data mining and learning analytics: An
  updated survey,'' \emph{WIREs Data Mining and Knowledge Discovery}, vol.~10,
  no.~3, p. e1355, 2020. [Online]. Available:
  \url{https://wires.onlinelibrary.wiley.com/doi/abs/10.1002/widm.1355}
\BIBentrySTDinterwordspacing

\bibitem{alnoori_employing_2025}
A.~Alnoori, A.~Mustafa, A.~Muttar, S.~Aldulaimi, and M.~Abdeldayem, ``Employing
  {Machine} {Learning} {Models} to {Predict} {Student} {Engagement} from {LMS}
  {Activity} {Logs} in the {GCC},'' May 2025, pp. 1--8.

\bibitem{rodriguez-ortiz_machine_2025}
M.~Rodríguez-Ortiz, P.~Santana-Mancilla, and L.~Anido-Rifón, ``Machine
  {Learning} and {Generative} {AI} in {Learning} {Analytics} for {Higher}
  {Education}: {A} {Systematic} {Review} of {Models}, {Trends}, and
  {Challenges},'' \emph{Applied Sciences}, vol.~15, p. 8679, Aug. 2025.

\bibitem{poellhuber_cluster-based_2023}
L.-V. Poellhuber, B.~Poellhuber, M.~Desmarais, C.~Leger, N.~Roy, and M.-C. Vu,
  ``Cluster-{Based} {Performance} of {Student} {Dropout} {Prediction} as a
  {Solution} for {Large} {Scale} {Models} in a {Moodle} {LMS},'' Mar. 2023, pp.
  592--598.

\bibitem{chen_utilizing_2020}
\BIBentryALTinterwordspacing
F.~Chen and Y.~Cui, ``\BIBforeignlanguage{en}{Utilizing {Student} {Time}
  {Series} {Behaviour} in {Learning} {Management} {Systems} for {Early}
  {Prediction} of {Course} {Performance}},''
  \emph{\BIBforeignlanguage{en}{Journal of Learning Analytics}}, vol.~7, no.~2,
  pp. 1--17, Sep. 2020. [Online]. Available:
  \url{https://learning-analytics.info/index.php/JLA/article/view/6777}
\BIBentrySTDinterwordspacing

\bibitem{lattin_analyzing_2003}
J.~M. Lattin, J.~D. Carroll, and P.~E. Green,
  \emph{\BIBforeignlanguage{en}{Analyzing {Multivariate} {Data}}}.\hskip 1em
  plus 0.5em minus 0.4em\relax Thomson Brooks/Cole, 2003, google-Books-ID:
  VXxuQgAACAAJ.

\bibitem{izenman_modern_2008}
A.~J. Izenman, \emph{\BIBforeignlanguage{eng}{Modern {Multivariate}
  {Statistical} {Techniques} {Regression}, {Classification}, and {Manifold}
  {Learning}}}, ser. Springer {Texts} in {Statistics}.\hskip 1em plus 0.5em
  minus 0.4em\relax New York, NY: Springer New York, 2008.

\bibitem{lamberti_william_franz_overview_2022}
W.~F. Lamberti, ``An {Overview} of {Explainable} and {Interpretable}
  {Artificial} {Intelligence},'' 2022.

\bibitem{hotelling_analysis_1933}
\BIBentryALTinterwordspacing
H.~Hotelling, ``Analysis of a complex of statistical variables into principal
  components,'' \emph{Journal of Educational Psychology}, vol.~24, no.~7, pp.
  498--520, Oct. 1933, publisher: Warwick \& York. [Online]. Available:
  \url{http://mutex.gmu.edu/login?url=http://search.ebscohost.com/login.aspx?direct=true&db=pdh&AN=1934-01354-001&site=ehost-live}
\BIBentrySTDinterwordspacing

\bibitem{kaiser_application_1960}
\BIBentryALTinterwordspacing
H.~F. Kaiser, ``\BIBforeignlanguage{en}{The {Application} of {Electronic}
  {Computers} to {Factor} {Analysis}},''
  \emph{\BIBforeignlanguage{en}{Educational and Psychological Measurement}},
  vol.~20, no.~1, pp. 141--151, Apr. 1960, publisher: SAGE Publications Inc.
  [Online]. Available: \url{https://doi.org/10.1177/001316446002000116}
\BIBentrySTDinterwordspacing

\bibitem{susnjak_learning_2022}
\BIBentryALTinterwordspacing
T.~Susnjak, G.~S. Ramaswami, and A.~Mathrani,
  ``\BIBforeignlanguage{en}{Learning analytics dashboard: a tool for providing
  actionable insights to learners},''
  \emph{\BIBforeignlanguage{en}{International Journal of Educational Technology
  in Higher Education}}, vol.~19, no.~1, p.~12, Feb. 2022. [Online]. Available:
  \url{https://doi.org/10.1186/s41239-021-00313-7}
\BIBentrySTDinterwordspacing

\bibitem{XAI2018}
A.~Adadi and M.~Berrada, ``Peeking inside the black-box: A survey on
  explainable artificial intelligence (xai),'' \emph{IEEE Access}, vol.~6, pp.
  52\,138--52\,160, 2018.

\bibitem{peach_data-driven_2019}
\BIBentryALTinterwordspacing
R.~L. Peach, S.~N. Yaliraki, D.~Lefevre, and M.~Barahona, ``Data-driven
  unsupervised clustering of online learner behaviour,'' Jul. 2019. [Online].
  Available: \url{http://arxiv.org/abs/1902.04047}
\BIBentrySTDinterwordspacing

\bibitem{Jain2010}
A.~K. Jain, ``Data clustering: 50 years beyond k-means,'' \emph{Pattern
  Recognition Letters}, vol.~31, no.~8, pp. 651--666, 2010.

\bibitem{alzahrani_identifying_2025}
\BIBentryALTinterwordspacing
N.~Alzahrani, M.~Meccawy, H.~Samra, and H.~A. El-Sabagh,
  ``\BIBforeignlanguage{en}{Identifying {Weekly} {Student} {Engagement}
  {Patterns} in {E}-{Learning} via {K}-{Means} {Clustering} and {Label}-{Based}
  {Validation}},'' \emph{\BIBforeignlanguage{en}{Electronics}}, vol.~14,
  no.~15, p. 3018, Jan. 2025. [Online]. Available:
  \url{https://www.mdpi.com/2079-9292/14/15/3018}
\BIBentrySTDinterwordspacing

\bibitem{ouassif_empowering_2025}
\BIBentryALTinterwordspacing
K.~Ouassif, B.~Ziani, J.~Herrera-Tapia, and C.~A. Kerrache,
  ``\BIBforeignlanguage{en}{Empowering {Education}: {Leveraging} {Clustering}
  and {Recommendations} for {Enhanced} {Student} {Insights}},''
  \emph{\BIBforeignlanguage{en}{Education Sciences}}, vol.~15, no.~7, p. 819,
  Jul. 2025. [Online]. Available: \url{https://www.mdpi.com/2227-7102/15/7/819}
\BIBentrySTDinterwordspacing

\bibitem{xu_leveraging_2025}
\BIBentryALTinterwordspacing
Z.~Xu, F.~H. Choudhury, S.~Ma, T.~P. Murphrey, and K.~E. Dooley,
  ``\BIBforeignlanguage{en}{Leveraging {Learning} {Analytics} to {Model}
  {Student} {Engagement} in {Graduate} {Statistics}: {A} {Problem}-{Based}
  {Learning} {Approach} in {Agricultural} {Education}},''
  \emph{\BIBforeignlanguage{en}{Behavioral Sciences}}, vol.~15, no.~10, p.
  1360, Oct. 2025. [Online]. Available:
  \url{https://www.mdpi.com/2076-328X/15/10/1360}
\BIBentrySTDinterwordspacing

\bibitem{james_introduction_2013}
G.~James, D.~Witten, T.~Hastie, and R.~Tibshirani, Eds., \emph{An introduction
  to statistical learning: with applications in {R}}, ser. Springer texts in
  statistics.\hskip 1em plus 0.5em minus 0.4em\relax New York: Springer, 2013,
  no. 103.

\end{thebibliography}
\appendices

\section{Context}

\subsection{Course Description}

George Mason University (GMU)'s course catalog states that Computing for Scientists, CDS 130, ``Covers use of computers to solve practical scientific problems. Topics include creating effective scientific presentations, analysis of experimental data, online literature, data/information ethics, scientific modeling, and communication/collaboration tools. Designed to equip students with the knowledge and confidence they need to use future hardware and software systems both as students and throughout their scientific careers.".  Thus, CDS 130 is a course that covers the fundamentals for a student appropriately to understand and interact with a computer for the purposes of scientific discovery.

\subsection{Expanded Literature Review}

A review of existing learning analytics dashboards found that most rely on purely descriptive statistics, and that even the few dashboards incorporating predictive outputs typically fail to explain how those predictions were generated\cite{susnjak_learning_2022}. This lack of transparency undermines user trust and raises concerns related to fairness and accountability in educational decision-making. In response, some researchers have proposed integrating Explainable AI (XAI) techniques to make model reasoning interpretable to both students and faculty\cite{susnjak_learning_2022, XAI2018}.

Collectively, these limitations, including the narrow focus on behavioral measures, the circularity of supervised methods, and the lack of interpretability in existing systems, have motivated growing interest in unsupervised machine learning approaches to LMS data. Rather than relying on final grades or other predefined labels, unsupervised methods allow behavioral patterns to emerge directly from the data \cite{peach_data-driven_2019}. K-Means clustering \cite{Jain2010}, for example, has been used to sort students into high, moderate and low engagement, validated against external engagement indicators rather than predefined labels \cite{alzahrani_identifying_2025}. Similar clustering approaches combined with recommendation systems have identified student subgroups linked to specific academic behaviors, enabling group-level pedagogical recommendations \cite{ouassif_empowering_2025}. Notably, one study applying K-Means clustering to Canvas LMS data from a graduate statistics course found that the highest-performing students exhibited lower levels of LMS engagement than lower-performing students \cite{xu_leveraging_2025}, a finding that directly contrasts with the common assumption that greater platform activity reflects greater engagement. Taken together, this body of work demonstrates that unsupervised techniques are able to reveal the latent behavioral pattern that grade based supervised models are structurally unable to capture.

\section{Additional Results}
\label{app:add_results}

\begin{figure}[!t]
\centering
\includegraphics[width=\columnwidth]{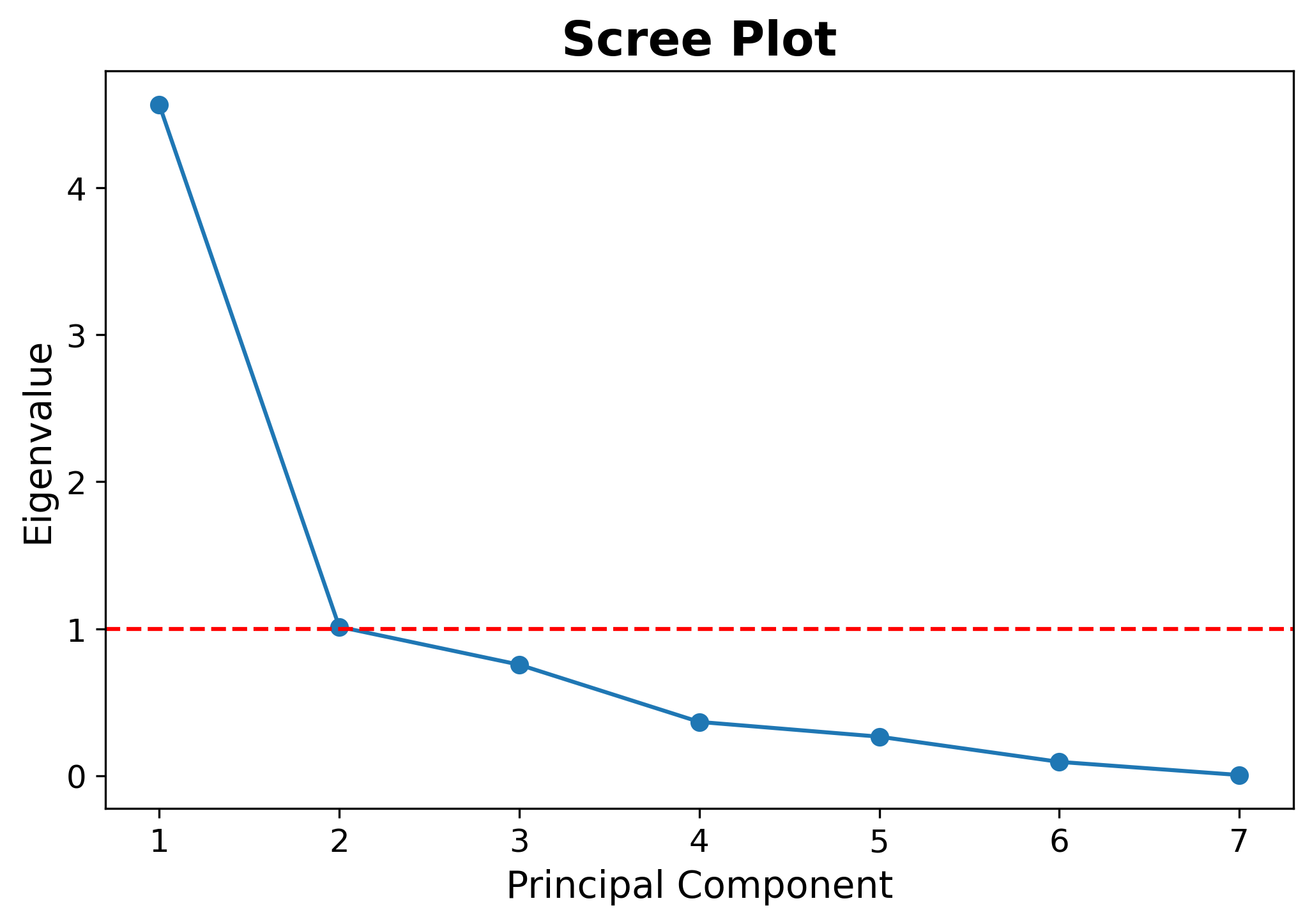}
\caption{Scree plot showing the eigenvalue for each principal components.}
\label{fig:feature_distribution}
\end{figure}

The distribution of these engineered features is shown in Fig.~\ref{fig:feature_distribution}.

\begin{figure}[!t]
\centering
\includegraphics[width=\columnwidth]{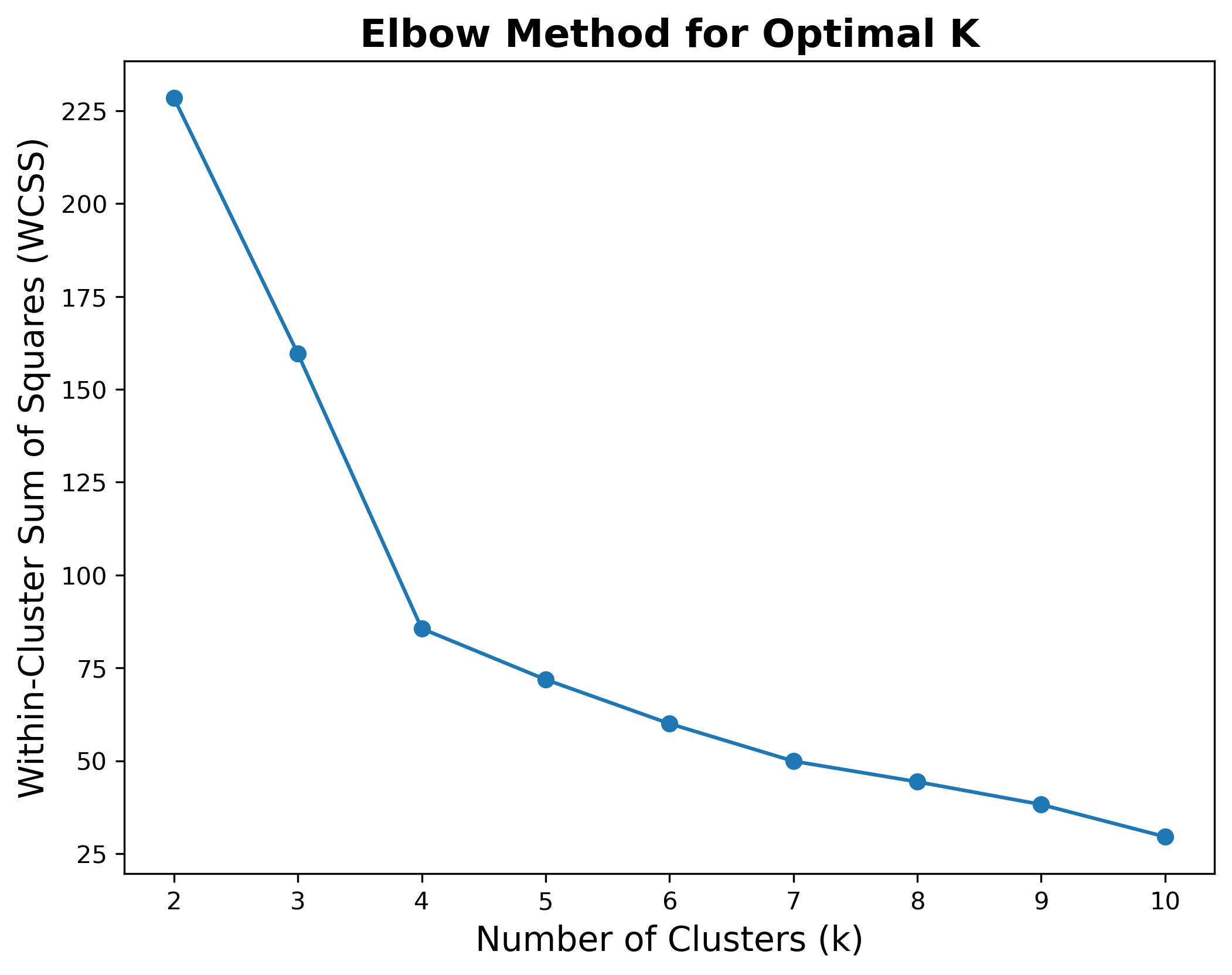}
\caption{Elbow plot used to determine the optimal number of clusters.}
\label{fig:elbow_plot}
\end{figure}

\subsection{Clustering and Model Selection}

K-Means clustering is then applied to the PC space to group students based on similarities in engagement behavior.  This was performed for exploratory purposes, and did not meaningfully contribute to our main insights.  K-Means partitions the dataset into K distinct, non-overlapping clusters.  

The notation and formulation for K-Means presented in this section follow \cite{james_introduction_2013}. Let $C_1, C_2, \ldots, C_K$ denote the sets containing the indices of the observations in each cluster, where each observation belongs to exactly one cluster. Optimal clustering is one for which the within-cluster variation is as small as possible. The within-cluster variation for cluster $C_k$ is defined using squared Euclidean distance:

\begin{equation}
W(C_k)=\frac{1}{|C_k|}
\sum_{i,i' \in C_k}
\sum_{j=1}^{p}
\left(x_{ij}-x_{i'j}\right)^2
\end{equation}

where $|C_k|$ is the number of observation in cluster $C_k$, $x_{ij}$ is the value of feature $j$ for observation $i$, and the sum is over all pairs of observations within the cluster . The algorithm seeks to minimize the total within-cluster variation across all $K$ clusters:

\begin{equation}
\min_{C_1,\ldots,C_K}
\sum_{k=1}^{K} W(C_k)
\end{equation}

The algorithm proceeds by iteratively assigning each student to the nearest cluster centroid $\mu_k$ (the mean vector of all observations in $C_k$), then recomputing the centroids, until assignments no longer change. Since K-Means finds a local rather than a global optimum, the algorithm runs multiple times from different random starting points and the one with the lowest total within-cluster variation is selected. This enables the identification of natural groupings of students engagement behavior without using final grades or any other predefined labels.

K-Means clustering was applied separately to both the two-component and three component PCA representations. For two-component solution, since K-Means needs the number of clusters $K$ to be set ahead of time, the best value of $K$ was decided using the elbow method, which plots the within-cluster sum of squares (WCSS) against different values of $K$ and looks for the point where adding more clusters stops making much of a difference. Values of $K$ from 2 to 10 were tested, and the WCSS curve dropped sharply from $K=2$ through $K=4$ and then flattened out, with only small, gradual decreases from $K=5$ onward. Based on this, $K=4$ was chosen as the optimal number of clusters, as shown in Fig.~\ref{fig:elbow_plot}. Subsequently, the same values of $K=4$ were applied to the three-component solution to preserve consistency between the two representations, allowing the clustering of the three-component solution to be visualized as a three-dimensional extension of the same cluster structure identified in the two-component solution. For both representations, the algorithm was run with k-means++ initialization and 10 random restarts to avoid getting stuck on a bad starting point, and the one with the lowest WCSS was kept. 

\subsection{PCA Components}

Table \ref{tab:pca_loadings} provides the first 3 PCA components. 

\begin{table}[!htbp]
\caption{PCA Loadings for the first 3 PCs.}
\label{tab:pca_loadings}
\centering
\footnotesize
\renewcommand{\arraystretch}{1.2}
\begin{tabular}{|l|r|r|r|}
\hline
\textbf{Feature} & \textbf{PC1} & \textbf{PC2} & \textbf{PC3} \\
\hline
Page Views                  &  0.308 &  0.367 &  0.698 \\
Participations              &  0.377 & -0.263 & -0.068 \\
Missing or Late             & -0.445 &  0.228 &  0.114 \\
On-Time Submissions         &  0.445 & -0.208 & -0.131 \\
Submission Score            &  0.433 & -0.152 & -0.220 \\
Login Variance              &  0.176 &  0.772 & -0.581 \\
Total Logins                &  0.385 &  0.288 &  0.305 \\
\hline
\end{tabular}
\end{table}

\end{document}